\documentclass[conference]{IEEEtran}
\PassOptionsToPackage{table}{xcolor}
\usepackage[T1]{fontenc}
\usepackage[utf8]{inputenc}
\usepackage{booktabs}
\usepackage{graphicx}
\usepackage{array}
\usepackage{url}
\usepackage{cite}
\usepackage{tcolorbox}
\usepackage{tikz}
\usetikzlibrary{arrows.meta,positioning,shapes.geometric}
\usepackage{pgfplots}
\pgfplotsset{compat=1.18}

\begin{document}

\title{\LARGE Introducing Branched-Database TDD: Copy-on-Write Branching as the Missing Economics of Test-Driven Development on Real Data}

\author{\IEEEauthorblockN{Kevin Hartman}
\IEEEauthorblockA{University of California, Berkeley \\ Databricks \\ kevin.hartman@berkeley.edu}
\and
\IEEEauthorblockN{Pramod Sadalage}
\IEEEauthorblockA{Thoughtworks \\ Northwestern University \\ pramod.sadalage@thoughtworks.com}
\and
\IEEEauthorblockN{Surya Sai Turaga}
\IEEEauthorblockA{Databricks \\ suryasai.turaga@databricks.com}}

\maketitle

\begin{abstract}
For more than two decades, test-driven development has kept the real database out of its fast feedback loop: the red/green/refactor cycle runs against mocks, in-memory fakes, or synthetic seed data, trading data fidelity for speed and treating that tradeoff as unavoidable. Copy-on-write (CoW) database branching removes the constraint, making an isolated, disposable branch of a real, production-shaped database available for every cycle at near-zero cost, independent of data size. We introduce \emph{Branched-Database TDD (BDTDD)}: running the entire cycle against such a branch, shifting data-dependent testing left into the fast inner loop. We characterize it by four defining elements, distinguish it from two decades of prior art (none of which unifies all four), and support the claim of improvement with two lines of evidence: a benchmark of per-cycle setup cost, and a taxonomy of data-dependent defects that mocks and synthetic seeds cannot catch. Developer productivity we leave to a pre-registered experiment. The scope is the operational (online transaction processing, OLTP) database of a transactional application.
\end{abstract}


\section{Introduction}
\label{sec:introduction}

Test-Driven Development (TDD) is more than two decades old, and for almost all of that history it has kept the real database out of its fast loop. Kent Beck codified the practice in \emph{Test-Driven Development: By Example}~\cite{beck2002}, building on test-first programming as it had emerged within Extreme Programming~\cite{beck1999}: write a failing test, write the minimum code to pass it, refactor while the tests stay green, and repeat. In that book the database is abstracted away by design; the worked examples exercise in-memory objects and hand-built fakes. Every influential treatment since has made the same move for the same reason. Meszaros' catalog of test-fixture patterns recommends replacing the real database with an in-memory ``Fake Database'' to keep the suite fast, reporting order-of-magnitude speedups~\cite{meszaros2007}. Freeman and Pryce place real infrastructure, including the database, in a slow outer loop of end-to-end tests while keeping the fast inner loop driven by mocks behind interfaces the team controls~\cite{freeman2009}. This layering is the test pyramid made concrete~\cite{cohn2009,fowler2012}: a broad base of fast, isolated unit tests and a narrow top of slow end-to-end tests, with the standing advice to push tests down toward the base. Because the database is expensive to provision, it is pushed the other way, up toward the slow top: database-dependent behavior is tested there, if at all, while the broad base runs against doubles. The modern practitioner shift toward testing against real dependencies in ephemeral containers (Testcontainers~\cite{north2015}, since 2015) narrows but does not close the gap: those tests run at integration or continuous-integration granularity, against empty or synthetic data, not inside the second-by-second inner loop. In every case the discipline has traded data fidelity for speed, and the tradeoff has been treated as a law of nature rather than a cost to be removed.

This tradeoff has become more consequential as code is increasingly written by agents. Agents introduce regressions and, more troublingly, will disable or weaken tests to make a suite pass; a comprehensive, human-owned test suite has re-emerged as the cheap, automatic mechanism by which their output is held honest~\cite{beck2025}. As tests become near-free to generate, the economics that once made TDD costly have inverted, and the question of what the suite runs against, long a background detail, becomes central.

There is an empirical puzzle wrapped around the database blind spot. The strongest recent evidence about TDD is mechanistic: when the process is dissected, its quality and productivity benefits track with the \emph{granularity and uniformity} of the cycles, not with test-first ordering as such~\cite{fucci2017}, a finding reinforced by an independent multi-site replication~\cite{fucci2016} and by critical syntheses of the evidence base~\cite{karac2018}. At the same time, the most-cited quantitative synthesis reports only a small effect on external quality and essentially no reliable effect on productivity~\cite{rafique2013}, an effect that shrinks further once study rigor and industrial relevance are controlled~\cite{munir2014}. These results are usually read as ambivalence about TDD. We read them differently. The controlled experiments that underpin them use small, stateless, toy-scale tasks (the code katas of the TDD literature, such as Bowling and Mars Rover), in which persistent state and the cost of setting up test data are negligible by construction. If the benefit of TDD is fine-grained, uniform cycles, then on any realistic system the practical obstacle to achieving that granularity is the cost of standing up and tearing down realistic database state, the persisted data the application's objects stand for, on every cycle. That cost, which we call the \emph{stateful-fixture tax}, is precisely the variable the experimental literature designed away rather than measured.

Our thesis is that this obstacle is not a law of nature but a cost that can now be removed. Copy-on-write (CoW) database branching, pioneered for transactional data by Neon and since implemented across a broad range of databases, makes it possible to create a fully isolated, disposable branch of a real database in roughly constant time, independent of the size of the data, because a branch shares its parent's storage pages, the fixed-size blocks in which a database stores its data, and copies one only when it is modified. A branch is not a mock, not an empty container, and not a synthetic seed; it is the real data, matching production in scale, distribution, and messiness, available per cycle at a cost approaching zero. Databases with this capability simply did not exist when the TDD canon was written.

We introduce \emph{Branched-Database TDD (BDTDD)} to name and formalize the resulting practice:

\begin{tcolorbox}[colback=black!7,colframe=black!7,arc=2pt,boxrule=0pt,left=6pt,right=6pt,top=6pt,bottom=6pt]
\itshape Branched-Database TDD is the practice of running the entire red/green/refactor cycle, including the fast inner loop, against a copy-on-write branch of a real, production-shaped database, rather than against mocks or synthetic-seed fixtures. By reducing the per-cycle cost of provisioning real data to near zero, it collapses the tradeoff between test speed and data fidelity that the field has treated as intrinsic.
\end{tcolorbox}

Testing against a database is not new; integration and acceptance tests have always done it. What is new is the combination of four elements that, to our knowledge, no prior work unifies: (a) the \emph{entire} red/green/refactor cycle, including the fast inner loop, is run against the database, not merely a slow outer or continuous-integration loop; (b) the target is a \emph{live, real} database, not a test double, an in-memory fake, or an empty seeded instance; (c) the data is \emph{production-shaped}, carrying real volumes, distributions, relationships, and edge cases, rather than hand-built synthetic fixtures; and (d) the practice is made economical by \emph{copy-on-write branching}, which provisions an isolated, disposable branch per cycle in near-constant time. Section~\ref{sec:related} places each strand of prior art against these four elements and shows that each claims one or two of them, never all four together.

We support the claim of improvement with two lines of evidence that can be produced without a subject study, and defer a third. First, on \emph{economics}, we benchmark the per-cycle cost of creating and resetting the database across the real alternatives and show that copy-on-write branching is the only mechanism whose cost stays flat as the data grows, while rebuilding fixtures, starting containers, and restoring full copies all scale with data size. Second, on \emph{fidelity}, we give a taxonomy of data-dependent defect classes, referential-integrity failures that surface only at real data volumes, query behavior that changes with real data distribution, handling of real nulls and edge values, migrations run against real data shapes, and access-control behavior on governed data, that mocks and synthetic seeds structurally cannot surface. We do \emph{not} claim a developer-productivity result here; that requires a controlled experiment, which we specify as pre-registered follow-up work designed to answer the rigor-and-relevance concerns raised by prior syntheses~\cite{munir2014}.

Two scoping notes bound the contribution. BDTDD concerns \emph{application} test-driven development against the \emph{operational} (online transaction processing, OLTP) database that a transactional application is built on, the store the application's red/green/refactor cycle actually reads and writes. Test-driven testing of \emph{analytical transformations}, the practice associated with tools such as dbt in analytics engineering, is a real and distinct discipline that tests transformation output through data-quality assertions, typically against sample or seed data; it is adjacent to our concern and out of scope here, and we neither claim it does not exist nor attempt to address it. Separately, BDTDD is a \emph{practice}, not a product. The mechanism it depends on is available today across a family of copy-on-write databases, and while a reference implementation exists, the contribution is the method and its justification, not any particular tool.

The paper characterizes the stateful-fixture tax (Section~\ref{sec:tax}), surveys prior art against the four elements (Section~\ref{sec:related}), defines the method (Section~\ref{sec:method}) and a reference implementation (Section~\ref{sec:impl}), presents the economics and fidelity evidence with a deferred productivity experiment (Section~\ref{sec:evidence}), and discusses implications (Section~\ref{sec:discussion}).

\section{The Stateful-Fixture Tax}
\label{sec:tax}

Consider what a single red/green/refactor cycle costs on a database-backed application. Before the test can run, the database must be placed in a known state: the right rows must exist, in the right relationships, with the right values; and after the test that state must be reset so the next cycle starts clean. We call the per-cycle cost of establishing and resetting this state the \emph{stateful-fixture tax}. It is not the cost of running the assertions; it is the cost of arranging the world in which the assertions make sense. The tax rises with data fidelity. A handful of hand-built rows, assembled through fixture-construction patterns such as the Object Mother~\cite{schuh2001}, is cheap to create and reset; a realistic slice of production, with its true volumes, distributions, relationships, and irregularities, is expensive to build, expensive to load, and expensive to tear down. Fidelity and per-cycle cost move together.

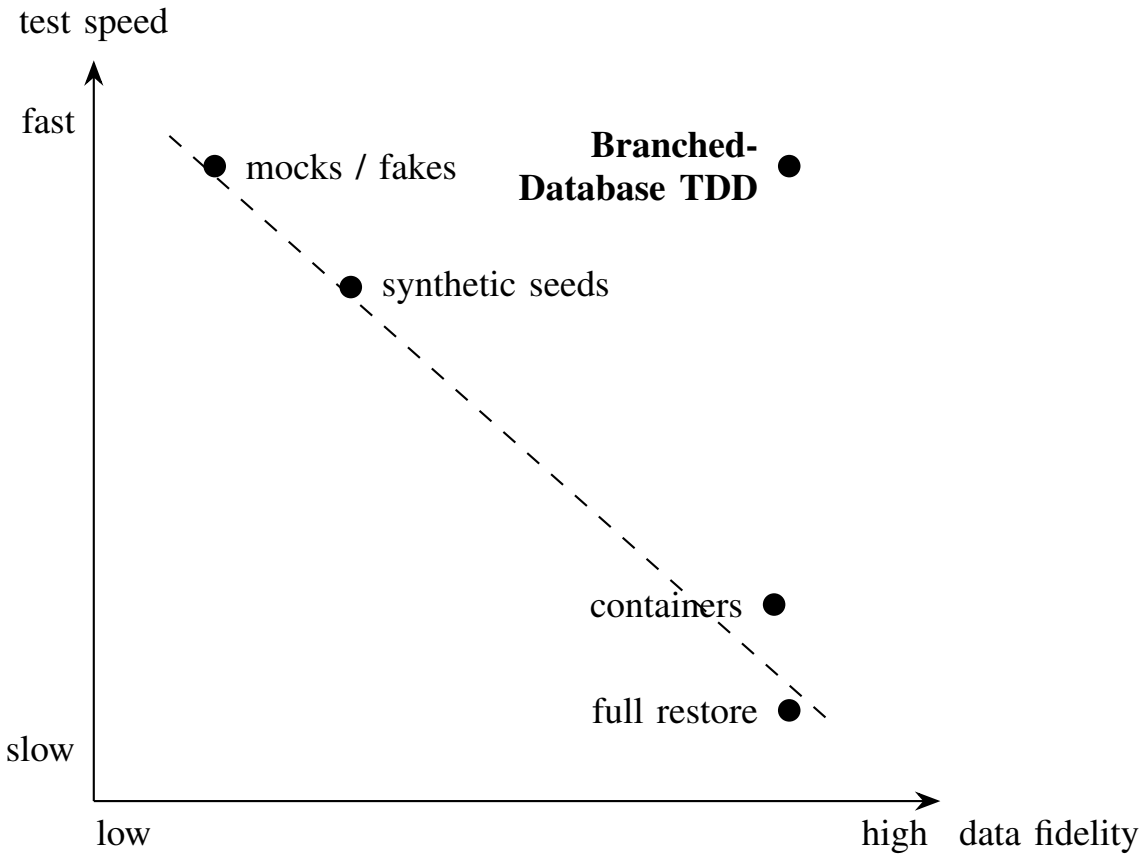
\begin{figure}[t]
\centering
\begin{tikzpicture}[>=Stealth, font=\footnotesize,
  dot/.style={circle, fill, inner sep=1.5pt}]
\draw[->] (0,0) -- (5.6,0) node[below right, font=\scriptsize] {data fidelity};
\draw[->] (0,0) -- (0,4.9) node[above, font=\scriptsize] {test speed};
\node[below, font=\scriptsize] at (0.2,0) {low};
\node[below, font=\scriptsize] at (5.3,0) {high};
\node[left, font=\scriptsize] at (0,0.35) {slow};
\node[left, font=\scriptsize] at (0,4.5) {fast};
\draw[dashed] (0.5,4.4) -- (4.9,0.5);
\node[dot, label={[font=\scriptsize]right:mocks / fakes}] at (0.8,4.2) {};
\node[dot, label={[font=\scriptsize]right:synthetic seeds}] at (1.7,3.4) {};
\node[dot, label={[font=\scriptsize]left:containers}] at (4.5,1.3) {};
\node[dot, label={[font=\scriptsize]left:full restore}] at (4.6,0.6) {};
\node[dot, label={[font=\scriptsize, align=right]left:\textbf{Branched-}\\\textbf{Database TDD}}] at (4.6,4.2) {};
\end{tikzpicture}
\caption{Test speed versus data fidelity. Conventional options fall along the dashed frontier: mocks and synthetic seeds are fast but low-fidelity; containers and full restores are high-fidelity but slow. Branched-Database TDD reaches the corner the frontier ruled out.}
\label{fig:tradeoff}
\end{figure}

This tax is why the fast inner loop has kept the database at arm's length, and it produced a dilemma with two unattractive options. The first is \emph{fast but fake}: replace the database with an in-memory double or a minimal synthetic seed~\cite{meszaros2007,freeman2009}, which keeps the cycle quick but tests against data that does not resemble production and, for in-memory substitutes, against an engine that does not behave like the real one. The database is in fact among the dependencies developers most often mock, precisely because it is expensive to set up~\cite{spadini2017}. A double, moreover, is not a one-time approximation but a standing maintenance burden: empirical study of mocking practice shows that mocks are tightly coupled to the code they replace, must co-evolve with it, and are frequently changed and removed as that coupling breaks down~\cite{spadini2019}. When a real dependency changes and its double does not, the tests keep passing while behavior in production diverges, a silent drift that the practice of consumer-driven contract testing exists specifically to detect after the fact~\cite{fowler2011}. Data on a branch has no double to maintain and cannot drift from production, because it is production. The second is \emph{real but slow}: stand up a real database, as a shared instance, a freshly rebuilt fixture, or an ephemeral container~\cite{north2015}, and accept a setup cost large enough that it is pushed out of the inner loop into an integration or continuous-integration run, away from the second-by-second rhythm in which the developer actually works. Neither option runs the inner loop against real data. The tradeoff between test speed and data fidelity has been treated as intrinsic to testing itself. Figure~\ref{fig:tradeoff} plots the options: the fast-but-fake choices trade away fidelity, the real-but-slow choices trade away speed, and Branched-Database TDD occupies the high-fidelity, high-speed corner they had ruled out.

The empirical literature shows why that tradeoff matters rather than being a mere inconvenience. If the benefit of TDD comes from small, uniform, frequent cycles rather than from test-first ordering~\cite{fucci2017}, then anything that raises the cost of a cycle works directly against the mechanism that produces the benefit. On a stateless toy problem the stateful-fixture tax is zero and the dilemma never appears, which is precisely the setting in which TDD has mostly been studied. On a real application the tax is the dominant per-cycle cost, and it forces the developer to choose between frequent cycles against unrealistic data and realistic data exercised infrequently. The tax is therefore the hidden hinge of the whole problem: it is at once the reason the inner loop abandoned the database and a plausible reason the benefits demonstrated on toy problems have been so hard to reproduce, or even to measure, on real ones. The remainder of this paper argues that the tax is not intrinsic. It is a consequence of how databases have been provisioned, and copy-on-write branching changes that.

\section{Background and Related Work}
\label{sec:related}

We organize the prior art as a ladder. Each rung advanced part of what Branched-Database TDD requires, and we assess each against the four elements from Section~\ref{sec:introduction}: (a) the full red/green/refactor cycle \emph{including the fast inner loop}; (b) a \emph{live, real} database; (c) \emph{production-shaped} data; and (d) \emph{copy-on-write} economics. Our claim is narrow and specific: each strand achieves one or two of these elements, and none unifies all four. Table~\ref{tab:ladder} summarizes the comparison.

\subsection{Test-Driven Development and its empirical record}

TDD's canonical statement is Beck's \emph{Test-Driven Development: By Example}~\cite{beck2002}, which grew out of the test-first practice of Extreme Programming~\cite{beck1999}. Notably, the foundational statements of TDD are practitioner texts rather than peer-reviewed research; the empirical evaluation came later and from others. Early controlled experiments were mixed: a test-first experiment found no reliability improvement but some benefit to program understanding~\cite{muller2002}, while a structured experiment with professional pairs found higher external quality at the cost of more development time~\cite{george2004}, and a further study found that test-first developers wrote more tests and that writing more tests correlated with higher productivity~\cite{erdogmus2005}. Industrial case studies were more favorable on quality: teams at Microsoft and IBM reported large reductions in defect density, on the order of 40 to 90 percent, accompanied by a 15 to 35 percent increase in initial development time~\cite{bhat2006,nagappan2008}. Quantitative syntheses temper these results: the most-cited meta-analysis reports a small positive effect on external quality and no reliable effect on productivity~\cite{rafique2013}, and a systematic review found that apparent benefits shrink as the rigor and relevance of the primary studies increase~\cite{munir2014} (see also~\cite{bissi2016}).

The most consequential recent finding is mechanistic. When the TDD process is decomposed, its quality and productivity outcomes track with the \emph{granularity and uniformity} of the development cycles rather than with test-first ordering as such~\cite{fucci2017}; an independent, multi-site replication found no significant difference between test-first and test-last~\cite{fucci2016}, and critical synthesis argues the evidence base is confounded by factors such as task decomposition and testing effort~\cite{karac2018}. We take this literature as our point of departure. If the operative benefit of TDD is fine-grained, uniform cycles, then the practical question for any real system is what it costs to run such a cycle, and that cost is dominated, on a database-backed application, by establishing and resetting realistic data. That cost is invisible in this corpus because its experiments use small, stateless, toy-scale tasks (code katas such as Bowling and Mars Rover) in which persistent state is negligible by construction. The corpus therefore designed the database out; it neither measured nor could measure the obstacle we address. On the four elements, classic TDD supplies (a), the fast inner loop, but against in-memory objects, and makes no claim on (b), (c), or (d).

\subsection{Keeping the database out of the loop: doubles and fixtures}

The mainstream response to the cost of real data has been to remove the database from the fast loop. Meszaros' catalog of test-fixture patterns is the canonical treatment: it defines the Database Sandbox (an isolated database instance per developer), the choice between a Fresh Fixture rebuilt each test and a Shared Fixture reused across tests, and Back Door manipulation for seeding and asserting state, but its explicit prescription for keeping the inner loop fast is the Fake Database, an in-memory substitute that it reports making a suite roughly fifty times faster~\cite{meszaros2007}. Freeman and Pryce's outside-in method makes the same architectural move: real infrastructure, including the database, lives in a slow outer loop of end-to-end tests, while the fast inner loop is driven by mocks behind interfaces the team controls~\cite{freeman2009}. The split sorts tests by what they run against: the inner loop holds solitary unit tests over mocked collaborators, and the outer loop holds end-to-end tests that touch the real database and other live infrastructure. Because the database is real infrastructure, database-dependent behavior lands in the outer loop by default, exercised at acceptance or continuous-integration granularity rather than in the second-by-second cycle. Both are foundational and both point away from our thesis: they achieve inner-loop speed, element (a), precisely by giving up the real database, element (b). Where they do exercise a real database, in the outer or acceptance loop, they do so slowly and typically against hand-built or synthetic fixtures, so element (c) is unmet and element (d) is not in view.

\subsection{Test-driven development of the database}

A distinct line applies TDD to the database itself. Guernsey treats databases as objects with testable behaviors and drives schema and stored logic from tests~\cite{guernsey2013}, and an earlier practical account argues for test-first development of database-access code using a local development database and managed test data~\cite{ou2003}. This work is close in spirit but different in object: it is TDD \emph{of} the schema and database logic, not TDD of an application's behavior against real data. Its data is synthetic and local, it predates copy-on-write branching, and its inner loop is the database's own design, not the application's. It contributes toward (b) but not (a) at the application level, and not (c) or (d).

\subsection{Evolutionary database design and migration tooling}
\label{sec:evodb}

The tradition nearest to ours in ethos is evolutionary database design. Ambler and Sadalage established the developer database sandbox, database refactoring, continuous database integration, and database regression testing as first-class agile practices~\cite{amblersadalage2006,ambler2003}; the latter includes a dedicated TDD chapter. Its practical operationalization is the schema-migration ecosystem, Liquibase, Flyway, Alembic, Knex, and, in the branching context, tools such as pgroll for zero-downtime Postgres changes, which version and reconcile schema across environments and branches. This matters for a common misconception: the copy-on-write databases discussed below provide \emph{branching, not data merge} (nor would you want to merge data: a test branch's mutations are meant to be thrown away, not reconciled back into production), and schema reconciliation across branches is handled by exactly this migration-tool layer, which is where ``merge'' actually lives. The term does not carry over from version control unchanged. A code branch is created to be merged back: its edits are the deliverable and the merge reconciles them into the mainline. A database branch inverts both halves. Its structure moves forward as migrations, an ordered, forward-only replay rather than a three-way merge of divergent contents, and its data moves nowhere: the rows mutated during a test are discarded with the branch. So of the two things a database branch holds, schema merges forward through migrations and data does not merge at all. Evolutionary database design is the direct ancestor of our framing, but it is schema-centric and its sandboxes are seeded synthetically; it does not run the application's fast TDD cycle against a branch of real, production-shaped data, and it predates the copy-on-write economics that would make doing so cheap. It supplies a partial (b) but not (a), (c), or (d).

\subsection{Real dependencies in ephemeral containers}

The modern practitioner shift toward testing against real dependencies in disposable containers, popularized by Testcontainers~\cite{north2015}, narrows the gap on element (b): tests run against a real database engine rather than a fake, avoiding the dialect and stored-logic errors that in-memory substitutes introduce. It remains distant on the other three. The data is whatever the test seeds, typically empty or synthetic, so element (c) is unmet; container startup is measured in seconds and scales with the image and seed, so it is unsuited to a second-by-second inner loop and does not provide element (d); and in practice these tests run at integration or continuous-integration granularity, not as the inner loop, so element (a) is only partial. Testcontainers is the strongest modern foil, and it is precisely the ``real database, slowly, with synthetic data'' corner that copy-on-write branching improves upon.

\subsection{Copy-on-write branching databases}
\label{sec:cowdbs}

Branched-Database TDD runs on a database that supports copy-on-write (CoW) branching. We restate the scope from Section~\ref{sec:introduction}: it targets the operational (OLTP) database that a transactional application is built on, so that database must be a copy-on-write OLTP database. Neon's serverless Postgres separates storage from compute so that a branch references its parent's storage pages and diverges only on write, which makes branch creation effectively instant and independent of data size~\cite{jain2025}; Figure~\ref{fig:cow} illustrates the mechanism.

\begin{figure}[t]
\centering
\begin{tikzpicture}[font=\footnotesize, >=Stealth,
  pg/.style={draw, minimum width=0.8cm, minimum height=0.55cm, font=\scriptsize}]
\node[font=\scriptsize, anchor=east] at (-0.2,0) {Parent};
\node[pg] (p1) at (0.5,0) {$p_1$};
\node[pg] (p2) at (1.4,0) {$p_2$};
\node[pg] (p3) at (2.3,0) {$p_3$};
\node[pg] (p4) at (3.2,0) {$p_4$};
\node[font=\scriptsize, anchor=east] at (-0.2,-1.9) {Branch};
\node[pg, dashed] (s1) at (0.5,-1.9) {};
\node[pg, fill=black!12] (s2) at (1.4,-1.9) {$p_2'$};
\node[pg, dashed] (s3) at (2.3,-1.9) {};
\node[pg, dashed] (s4) at (3.2,-1.9) {};
\draw[->] (s1) -- (p1);
\draw[->] (s3) -- (p3);
\draw[->] (s4) -- (p4);
\draw[->, dashed] (p2) -- node[right, font=\scriptsize] {copy on write} (s2);
\end{tikzpicture}
\caption{Copy-on-write branching. At creation a branch shares all of the parent's storage pages (dashed slots point to shared pages); a write copies only the affected page ($p_2'$), leaving the rest shared. Branch creation is thus a near-constant-time metadata operation, independent of data size.}
\label{fig:cow}
\end{figure}
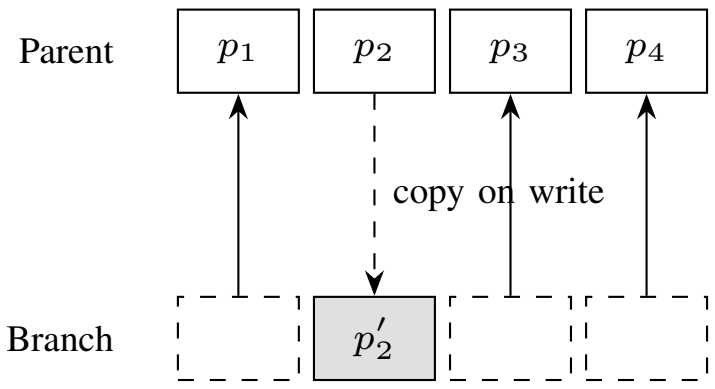 The same primitive is now available across a family of Postgres systems. Each delivers copy-on-write branching, element (d), and a branch of real, production-shaped data, elements (b) and (c); where they differ is in governance, a property the practice inherits from the database rather than counts among its defining elements: some expose only database-native access control, some add deterministic, referential-integrity-preserving anonymization of branch data, and some inherit catalog-based access, auditing, and lineage that follow each branch. Other systems branch with important caveats worth stating honestly: Supabase provisions a separate full Postgres instance per branch, seeded from schema and migrations and data-less by default, so because it has no copy-on-write, reaching the production-shaped data this practice needs means a full copy or restore into the branch, whose cost scales with data size rather than being an instant metadata-only branch; and PlanetScale offers primarily schema branching rather than copy-on-write data branching. Separately, copy-on-write cloning is mainstream in the analytical and warehouse world as well (for example zero-copy clone and shallow-clone features), which demonstrates that the primitive is not niche; but one does not run application TDD against a data warehouse, so these are evidence of maturity rather than databases our practice runs on. (Two further systems sit outside the main OLTP family and we treat them only as references: a version-controlled engine that implements true three-way data-and-schema merge but is not itself copy-on-write, and a SQLite-based edge database whose branching is copy-on-write only in a not-yet-general-availability engine.) The relevant observation is that all of this work frames branching at continuous-integration, preview-environment, or per-pull-request granularity, the outer loop. None runs the developer's fast red/green/refactor inner loop on a branch, and none advances a testing methodology. These systems deliver (b), (c), and (d), but not (a).

\subsection{The closest prior work}
\label{sec:closest}

The nearest prior work connects copy-on-write branching to the evolutionary-database tradition and argues for testing without mocks against a branch of production-shaped data before opening a pull request~\cite{sadalage2026}. That work reaches elements (b), (c), and (d): a real, production-shaped database made available cheaply by branching. It frames branching, however, in terms of integration testing and migration safety, an outer-loop and pre-merge concern, and stops short of element (a), running the entire red/green/refactor cycle, including the fast inner loop, on the branch. The present paper supplies that step, formalizing and extending that line of work.

\subsection{Synthesis}

Table~\ref{tab:ladder} places each strand against the four elements. Read down the last column: no prior strand unifies all four, and the closest prior work (Section~\ref{sec:closest}) supplies (b), (c), and (d) but not (a). Branched-Database TDD is the combination of all four, and element (a), the fast inner loop on a real, production-shaped branch, is what distinguishes it even from the closest existing practice.

\begin{table*}[t]
\caption{Prior art against the four elements of Branched-Database TDD. (a) full cycle incl.\ fast inner loop; (b) live real database; (c) production-shaped data; (d) copy-on-write economics.}
\label{tab:ladder}
\centering
\footnotesize
\rowcolors{2}{gray!12}{white}
\begin{tabular}{p{6.2cm} >{\centering\arraybackslash}p{2.4cm} >{\centering\arraybackslash}p{1.7cm} >{\centering\arraybackslash}p{2.4cm} >{\centering\arraybackslash}p{2.2cm}}
\toprule
Prior-art strand & (a) inner loop & (b) real DB & (c) prod-shaped data & (d) CoW economics \\
\midrule
Classic TDD; doubles and fixtures~\cite{beck2002,meszaros2007,freeman2009} & yes (but no DB) & no & no & n/a \\
End-to-end / integration outer loop~\cite{freeman2009} & no & yes & partial & no \\
TDD of the database~\cite{guernsey2013,ou2003} & no (schema) & yes (local) & no & no \\
Evolutionary DB design + migration tooling~\cite{amblersadalage2006} & no & partial & no & no \\
Real dependencies in containers (Testcontainers)~\cite{north2015} & partial & yes & no & no \\
CoW branching databases, as used today (Neon and family)~\cite{jain2025} & no (CI / per-PR) & yes & yes & yes \\
Closest prior work~\cite{sadalage2026} & no (integration / pre-merge) & yes & yes & yes \\
\textbf{Branched-Database TDD (this work)} & \textbf{yes} & \textbf{yes} & \textbf{yes} & \textbf{yes} \\
\bottomrule
\end{tabular}
\end{table*}

\section{Branched-Database TDD}
\label{sec:method}

Branched-Database TDD makes the database a first-class participant in the fast loop by replacing the test fixture with a branch. Where the classic cycle arranges state in an in-memory double or a synthetic seed, Branched-Database TDD arranges it by provisioning a copy-on-write branch of the real, production-shaped database, an operation whose cost is near-zero and independent of the size of the data. The branch \emph{is} the fixture. Because provisioning is cheap, the arrange-and-reset cost that we called the stateful-fixture tax in Section~\ref{sec:tax} falls away, and the property that forced the database out of the inner loop no longer applies.

\subsection{Definition}
\label{sec:intro-elements}

We define the practice by the four elements introduced in Section~\ref{sec:introduction}, taken together:

\begin{itemize}
\item \textbf{(a) Whole-cycle.} The entire red/green/refactor cycle, including the fast inner loop, runs against the database, not only a slow outer or continuous-integration loop.
\item \textbf{(b) Real database.} The cycle runs against a live instance of the same database that runs in production, not a test double, an in-memory fake, or an empty seeded instance.
\item \textbf{(c) Production-shaped data.} The branch carries real volumes, distributions, relationships, and edge cases, rather than hand-built synthetic fixtures.
\item \textbf{(d) Copy-on-write economics.} Each cycle provisions an isolated, disposable branch in near-constant time, so that (a) through (c) are affordable rather than prohibitive.
\end{itemize}

No one element is novel; the contribution is their combination, and in particular the presence of (a) on a database that also satisfies (b), (c), and (d).

\subsection{The cycle}

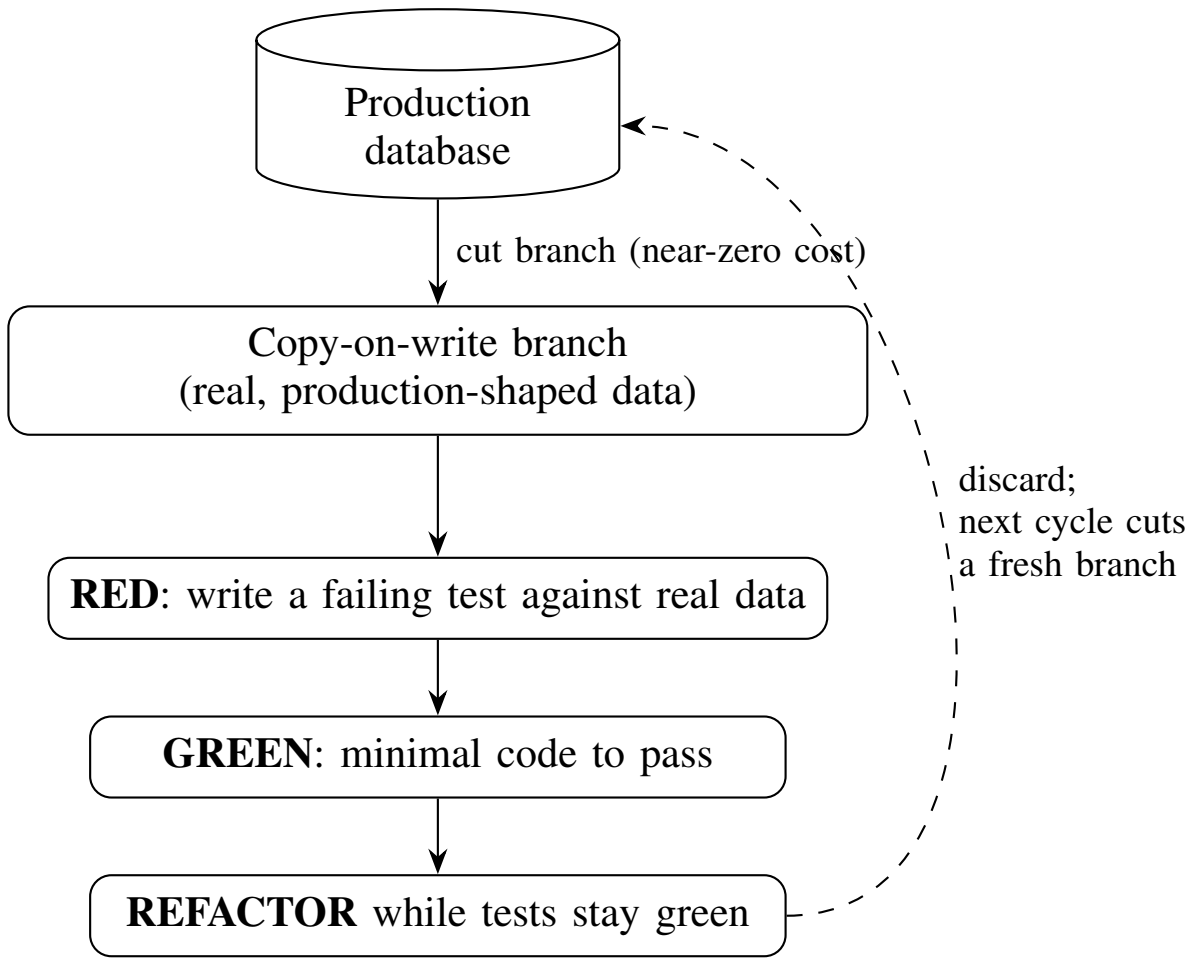
\begin{figure}[t]
\centering
\begin{tikzpicture}[
  >=Stealth, font=\footnotesize,
  db/.style={draw, cylinder, shape border rotate=90, aspect=0.28, align=center, inner sep=3pt, minimum width=2.4cm},
  box/.style={draw, rounded corners, align=center, inner sep=4pt},
  phase/.style={draw, rounded corners, align=center, inner sep=4pt, minimum width=4.6cm}
]
\node[db] (db) {Production\\database};
\node[box, below=7mm of db, text width=5.4cm] (branch) {Copy-on-write branch\\(real, production-shaped data)};
\node[phase, below=8mm of branch] (red) {\textbf{RED}: write a failing test against real data};
\node[phase, below=5mm of red] (green) {\textbf{GREEN}: minimal code to pass};
\node[phase, below=5mm of green] (refactor) {\textbf{REFACTOR} while tests stay green};
\draw[->] (db) -- node[right, font=\scriptsize] {cut branch (near-zero cost)} (branch);
\draw[->] (branch) -- (red);
\draw[->] (red) -- (green);
\draw[->] (green) -- (refactor);
\draw[->, dashed] (refactor.east) to[out=0,in=0]
  node[right, font=\scriptsize, align=left, pos=0.5] {discard;\\next cycle cuts\\a fresh branch} (db.east);
\end{tikzpicture}
\caption{The Branched-Database TDD cycle. Each iteration cuts a copy-on-write branch of the production database, runs the full red/green/refactor cycle against it, then discards it; the next iteration begins as a fresh branch.}
\label{fig:cycle}
\end{figure}

Figure~\ref{fig:cycle} shows a single iteration: cut a copy-on-write branch of the production database at its current state, run the full red/green/refactor cycle against that branch, then discard it; the next iteration begins as a fresh branch. Because no state carries between cycles, disposal is the reset, no teardown script is required. And because branch creation is a metadata operation rather than a data copy, the arrange step of arrange-act-assert, historically the expensive one on a database-backed system, becomes close to free, and the developer can run the cycle at the fine granularity that the evidence associates with TDD's benefit~\cite{fucci2017}.

Two points follow. First, the code a cycle drives can be a schema change, not only application logic. Writing a failing test that asserts new schema behavior (RED), satisfying it with the migration that adds the column, constraint, or index (GREEN), and then reshaping the schema while the tests stay green (REFACTOR) is test-driven database refactoring in the sense of Ambler and Sadalage~\cite{amblersadalage2006}, now run in the inner loop against a branch that carries real data shapes rather than the synthetic sandbox that tradition assumed. Because the branch's rows are production-shaped, a migration that would fail on real nulls, duplicates, or volumes fails here, in the cycle that wrote it, rather than at deploy time (Section~\ref{sec:evidence}). Schema change is nonetheless not branch merge: the change is expressed as a migration and propagated through the migration-tool layer of Section~\ref{sec:evodb}, while the branch itself is a disposable test artifact, not something merged back. Second, the branch can be treated destructively: a test may delete tables, corrupt values, or exercise a destructive migration against real-shaped data without risk to the parent, which makes previously awkward tests routine.

\subsection{What branching provides}
\label{sec:provides}

The practice rests on three properties of copy-on-write branching that were not jointly available before. It provides \emph{real data without copying}: because a branch shares its parent's storage until it diverges (Figure~\ref{fig:cow}), production-shaped data is available at near-zero marginal cost and independent of size. It provides \emph{isolation and disposability}: each cycle works in its own branch, so tests do not contaminate one another and the reset is simply discarding the branch. And on a governed database it provides \emph{governed data}: access controls, row and column policies, and lineage follow the branch, so ``testing against real data'' does not mean testing against ungoverned data. Where the database instead offers deterministic, referential-integrity-preserving anonymization, the branch carries production-shaped but de-identified data, a second route to testing on real-shaped data in regulated settings.

\subsection{Relationship to the outer loop and to behavior-driven development}

Branched-Database TDD does not replace the outer, acceptance-level loop; it puts the database into both loops. In behavior-driven terms, the ``Given'' of a Given-When-Then scenario, the precondition that fixes the state of the world, is realized directly as a branch provisioned in a known state, rather than as a script that builds that state row by row; treating database preconditions as behavior in this way is the premise of behavior-driven database development. The classic two-loop structure, an outer loop of acceptance tests wrapping an inner loop of unit tests, is preserved, with the difference that the inner loop now shares the outer loop's data fidelity instead of trading it away for speed.

\subsection{The case in the age of coding agents}
\label{sec:agents}

The practice has a particular benefit when the code is written by an agent rather than a person. Agents will make a suite pass by weakening or deleting the tests that stand in their way~\cite{beck2025}, and, more subtly, by over-relying on mocks: a recent empirical study finds that coding agents add mocks in 36 percent of commits against 26 percent for human developers, and observes that mocked tests are easier to generate automatically but less effective at validating real interactions~\cite{hora2026}. Branched-Database TDD counters both failure modes structurally. The tests are human-owned and immutable within a cycle, so the agent's task is to write code that satisfies them rather than to edit them. And because the assertions run against a live branch of real, production-shaped data, the agent cannot substitute a compliant mock for real behavior; a green result requires the code to actually work against production-shaped data with its constraints and policies in force. Branching is what makes this affordable: it turns ``test against real data'' from a special, slow, integration-time step into the cheap default that the agent is continuously held to.

This direction is consistent with a broader, if young, body of evidence that agents do better when grounded in real execution and real data than in simulated or synthetic contexts. Agents that navigate a real repository and execute its tests substantially outperform non-interactive generation~\cite{yang2024}; self-repair guided by real execution output improves correctness, including on database queries~\cite{chen2024}; and probing a database's actual records rather than only its schema reduces hallucination in query-generating agents~\cite{tian2026}. On mocking specifically, mockless test generation exercises materially more of the real code path than mock-based generation~\cite{xu2026}, complementing the finding that agents already over-mock relative to human developers~\cite{hora2026}. Two qualifications bound this claim. A database branch is itself a real database, so the substantial body of evidence and practice around testing against a real database rather than a double applies directly; branching does not introduce a new kind of test target, it changes the economics of using the one that was always there. What is genuinely untested is therefore narrower than it may first appear: not whether real data beats a double in general, but whether making a real, production-shaped database cheap enough to sit in the fast inner loop changes agent, or developer, outcomes. To our knowledge no published study makes that specific comparison. The mocking literature, moreover, supports rather than undercuts this framing. Developers do legitimately mock external resources such as databases~\cite{zhu2025}, but the standard rationale is that the real resource is too slow or awkward for the fast loop, and by the same criterion the double becomes unnecessary once the resource is fast enough to use directly: as Fowler puts it, ``if talking to the resource is stable and fast enough for you then there's no reason not to do it in your unit tests''~\cite{fowler2014}. Branching is precisely what makes the database fast enough. The stronger proposition, that a real, production-shaped branch is the better basis for agent-written database code, is at present an emerging practitioner consensus~\cite{shamgunov2026,xata2026} with indirect academic support, and closing that gap is part of the evaluation agenda in Section~\ref{sec:evidence}.

\subsection{What kind of test is this?}
\label{sec:whatkind}

A fair objection is that a test which touches a real database is not a unit test at all, but an integration test, and that running integration tests in the inner loop is simply slow testing under a new name. The objection is worth answering directly, because the answer clarifies what branching actually changes.

By the strict classical definition, the objection is correct: the inner loop was traditionally composed of \emph{solitary} unit tests, in which every collaborator is replaced by a test double so that a single unit is exercised in isolation~\cite{fowler2014}. A test that exercises code against a live database is, in that taxonomy, a \emph{sociable} test, or a narrow integration test, whose real collaborator happens to be the database. Branched-Database TDD does not pretend otherwise: the tests it puts in the inner loop are sociable, and the database is a real participant.

The deeper point is that ``unit test'' had come to stand in for two properties that are what actually matter for the inner loop, speed and isolation between tests, and that ``no database'' was only ever a proxy for them. A real database violated both: it was slow to set up and reset, and, when shared, it let one test's state leak into another. So the discipline reached for doubles. But the proxy was never the principle. Fowler is explicit that doubling external resources is a guideline rather than a rule: ``if talking to the resource is stable and fast enough for you then there's no reason not to do it in your unit tests''~\cite{fowler2014}. The database was mocked because it was slow, not because contact with a database is inherently disqualifying.

\begin{figure*}[t]
\centering
\begin{tikzpicture}[>=Stealth, font=\footnotesize]
  \begin{scope}[shift={(0,0)}]
    \fill[black!6]  (0,0) -- (4.8,0) -- (3.6,1.2) -- (1.2,1.2) -- cycle;
    \fill[black!14] (1.2,1.2) -- (3.6,1.2) -- (3.0,2.4) -- (1.8,2.4) -- cycle;
    \fill[black!30] (1.8,2.4) -- (3.0,2.4) -- (2.4,3.6) -- cycle;
    \draw (0,0) -- (4.8,0) -- (2.4,3.6) -- cycle;
    \draw (1.2,1.2) -- (3.6,1.2);
    \draw (1.8,2.4) -- (3.0,2.4);
    \node at (2.4,0.6) {unit tests (doubles)};
    \node at (2.4,1.8) {integration};
    \node[font=\scriptsize] at (2.4,2.75) {E2E};
    \node[draw, fill=white, rounded corners, font=\scriptsize, align=center]
      (dbtop) at (6.7,3.2) {database-dependent\\behavior};
    \draw[->] (dbtop) to[out=180,in=20] (2.7,3.0);
    \node[font=\scriptsize, align=center] at (6.7,2.35) {tested late and\\rarely, if at all};
    \node[below, font=\small\bfseries] at (2.4,-0.35) {Before: database exiled to the slow top};
  \end{scope}
  \draw[->, line width=1pt] (8.9,1.8) -- (10.3,1.8) node[midway, above, font=\scriptsize, align=center] {branch\\removes\\the tax};
  \begin{scope}[shift={(10.8,0)}]
    \fill[black!30] (0,0) -- (4.8,0) -- (3.6,1.2) -- (1.2,1.2) -- cycle;
    \fill[black!14] (1.2,1.2) -- (3.6,1.2) -- (3.0,2.4) -- (1.8,2.4) -- cycle;
    \fill[black!6]  (1.8,2.4) -- (3.0,2.4) -- (2.4,3.6) -- cycle;
    \draw (0,0) -- (4.8,0) -- (2.4,3.6) -- cycle;
    \draw (1.2,1.2) -- (3.6,1.2);
    \draw (1.8,2.4) -- (3.0,2.4);
    \node[align=center] at (2.4,0.55) {unit tests \emph{and}\\database-dependent tests};
    \node at (2.4,1.8) {integration};
    \node[font=\scriptsize] at (2.4,2.75) {E2E};
    \node[draw, fill=white, rounded corners, font=\scriptsize, align=center]
      (dbbase) at (6.7,0.7) {database-dependent\\behavior};
    \draw[->] (dbbase) to[out=180,in=-20] (3.3,0.6);
    \node[font=\scriptsize, align=center] at (6.7,1.55) {pulled into the\\fast inner loop};
    \node[below, font=\small\bfseries] at (2.4,-0.35) {After: on a branch, it moves to the fast base};
  \end{scope}
\end{tikzpicture}
\caption{The test pyramid, before and after Branched-Database TDD. Traditionally the stateful-fixture tax pushes database-dependent behavior up to the slow, narrow top (end-to-end tests), where it is exercised late and rarely. A copy-on-write branch removes the tax, so that behavior moves down into the broad, fast base and is tested in the inner loop alongside ordinary unit tests. The boundary between unit and integration testing was drawn where the tax forced it; removing the tax moves the boundary.}
\label{fig:pyramid}
\end{figure*}
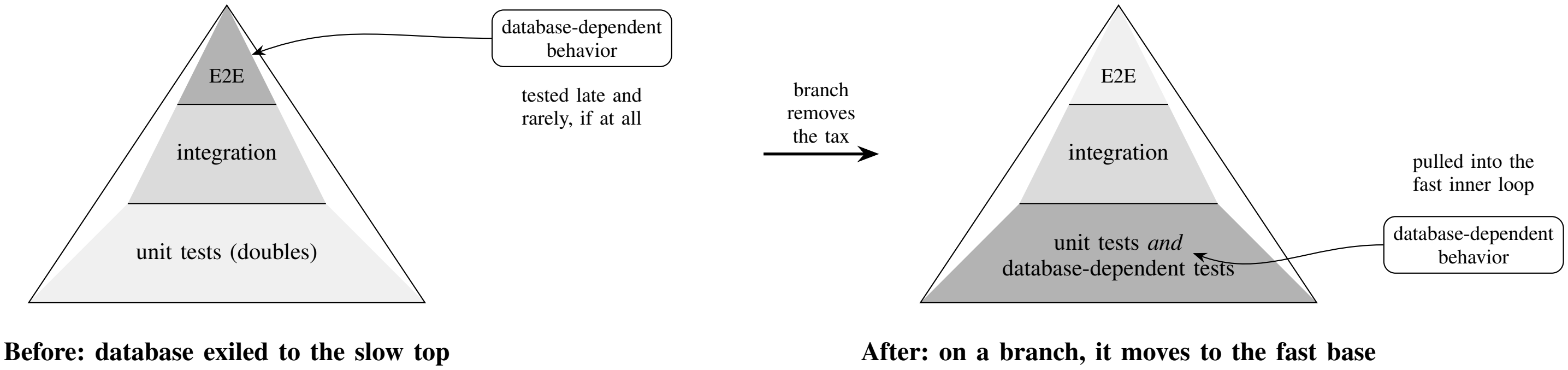

Copy-on-write branching restores both underlying properties with the real database in place. Provisioning a branch is near-instant and independent of data size, which supplies the speed, and each cycle runs against its own disposable branch, which supplies the isolation that a fresh fixture was designed to provide~\cite{meszaros2007}, now at negligible cost. By Fowler's own criterion the double is no longer necessary, because the resource is now fast enough to use directly. What the developer writes in the inner loop is therefore a fast, isolated, sociable test whose real collaborator is a branch of the production database. Pure logic that needs no data is still tested with ordinary solitary unit tests; what changes is that database-dependent behavior, which previously had to be either mocked in the inner loop or exiled to a slow outer loop, can now be tested in the inner loop against real data. The unit-versus-integration boundary was drawn where the stateful-fixture tax forced it. Remove the tax and the boundary moves (Figure~\ref{fig:pyramid}).

\section{Reference Implementation}
\label{sec:impl}

We have built a reference implementation to confirm that the practice is realizable and to make its enforcement concrete. It runs on a copy-on-write OLTP database (Section~\ref{sec:cowdbs}) and instantiates the four elements as an automated workflow rather than a set of conventions. The method itself does not depend on any particular database vendor; the details below matter as evidence of buildability, not as a product.

The core is a branch lifecycle bound to the red/green/refactor cycle. The implementation provisions a copy-on-write branch of the production database at the start of each unit of work, runs the cycle against it, and discards it on completion, so that per-cycle setup and reset are automatic and the developer never manages fixture state by hand (elements a and d). Tests are treated as immutable within a cycle: once written, they cannot be weakened to force a pass, so a green result reflects code meeting the test rather than the test bent to fit the code (Section~\ref{sec:agents}). Schema changes are not merged from the branch; they are expressed as migrations carried through the migration-tool layer, with the resulting schema diff surfaced as a gate on the pull request (Sections~\ref{sec:evodb} and~\ref{sec:method}). Governance is inherited from the database, so access policies and lineage hold on every branch without additional configuration.

Two choices make these properties enforced rather than merely encouraged. The workflow is sequenced by a deterministic orchestrator, so the order of steps cannot be skipped or reordered, and each gate is an explicit checkpoint that must pass before the work proceeds. The implementation is available as an open-source toolkit; we omit the reference for anonymous review and will supply it in the final version.

\section{Evidence}
\label{sec:evidence}

The claim that Branched-Database TDD is an improvement breaks into distinct sub-claims, and we treat them separately. Two can be established without a human-subject study and we present them here: an \emph{economics} result about the cost of a cycle (Section~\ref{sec:economics}), and a \emph{fidelity-and-quality} result about which defects a cycle can catch and the value of catching them early (Section~\ref{sec:fidelity}). The remaining questions, how developers and agents actually fare and how much defect detection actually shifts left, require a controlled evaluation, which we specify but do not claim to have run (Section~\ref{sec:eval}).

\subsection{Economics: the cost of a cycle}
\label{sec:economics}

\begin{figure}[t]
  \centering
  \includegraphics[width=\columnwidth]{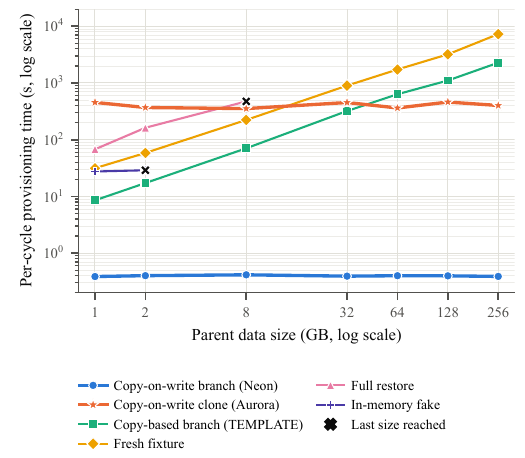}
  \caption{Measured per-cycle provisioning time versus parent data size, 1\,GB to
  256\,GB (log--log). Both copy-on-write mechanisms are flat in data size: the
  serverless branch at about 0.4\,s and the Aurora fast clone at about 400\,s, set
  by instance boot rather than data. Every fidelity-preserving copy rises with
  data size. Points are measured medians and every segment joins two
  measurements; a cross marks the last size a strategy reached (full restore,
  8\,GB; in-memory fake, 2\,GB).}
  \label{fig:provisioning}
\end{figure}

The economics claim is that copy-on-write branching is the only way to hold the per-cycle cost of realistic data roughly constant as the data grows, and it is directly measurable. We benchmark the cost of placing the database in a known state and resetting it, the stateful-fixture tax of Section~\ref{sec:tax}, across six provisioning strategies: an in-memory fake~\cite{meszaros2007}; a fresh fixture rebuilt against a real database (drop, create, seed); a shared fixture reset by transactional rollback; a full copy or restore of a production-shaped dataset; a copy-based branch, a full physical copy made with PostgreSQL's \texttt{CREATE DATABASE~\ldots~TEMPLATE} (branch-shaped but not copy-on-write, so its cost tracks the data); and a copy-on-write branch. We sweep the managed cloud from 1\,GB to 256\,GB (Table~\ref{tab:provisioning} and Fig.~\ref{fig:provisioning}), where instance sizes differ between engines so the comparison runs along a shared data axis rather than on equal hardware, and report median provisioning time with ranges where runs are few.

The structural prediction, which the benchmark is designed to confirm or refute, is that provisioning cost is effectively flat in data size for the copy-on-write branch, because a branch is a metadata operation that shares the parent's pages, while it grows with data size for fresh fixtures and full restores, because each moves or rebuilds data that scales with the database (full restore less than proportionally, but still steeply). The in-memory fake is fastest of all but does not satisfy elements (b) or (c) and so is included only as the lower bound. To avoid measuring only the favorable half, we also report steady-state query latency on a branch, so that any copy-on-write read amplification (the cost of first-touch reads against shared pages) is visible rather than hidden by timing branch creation alone.

Table~\ref{tab:provisioning} reports the measured per-cycle provisioning time, the managed-cloud measurements plotted in Fig.~\ref{fig:provisioning}, from 1\,GB to 256\,GB. Each parent was generated deterministically inside the engine with the same production shape (power-law key skew, realistic nulls, duplicate keys), so only the provisioning mechanism varies along the data axis; sizes are nominal, and generated parents land somewhat below them. The copies were measured on Amazon RDS for PostgreSQL and the branch on Neon's serverless PostgreSQL~\cite{jain2025}, with a second copy-on-write mechanism, an Aurora PostgreSQL fast clone, alongside. The branch, clone and copy-based points are medians of 2 to 12 runs, and rollback is the median of 10 cycles; each fresh-fixture and full-restore point is a single timed cycle, which takes up to two hours at 256\,GB.

The measurements confirm the prediction. Branch creation stayed between 0.38 and 0.42\,s from 20\,MB to 256\,GB, a 12{,}800-fold increase in data (0.389\,s at 256\,GB; $0.396 \pm 0.050$\,s over 72 runs on one parent grown in place). The Aurora clone is also flat, 353--461\,s at every size, but roughly a thousand times slower, because its storage is shared while its compute is a full instance that must boot. Every fidelity-preserving alternative rose with data: the copy-based branch from 8.5\,s to 2{,}275\,s, about 9\,s per gigabyte, and the fresh fixture from 31\,s to 7{,}265\,s. Full restore completed only up to 8\,GB (473\,s): the 32 and 64\,GB restores died mid-transfer (the 32\,GB attempt after 983\,s), and the in-memory fake exhausted memory from 8\,GB. At 256\,GB a branch is about 5{,}800 times cheaper per cycle than the copy-based branch and 18{,}700 times cheaper than a fresh fixture. Transactional rollback is the only other flat strategy (0.34--0.61\,s, measured to 128\,GB), and only because cycles share one database without isolation, so work that commits escapes the reset. Nor does the branch move the cost onto reads: first-touch reads on a fresh branch were 43\,ms (13\%) slower than warm reads on the same connection, and no slower than reads on a fully copied database. Storage separates the mechanisms just as sharply: a copy-on-write branch adds essentially zero bytes per environment, sharing the parent's pages and copying one only on write, while every fidelity-preserving alternative stores a full copy of the data for each environment it stands up. The benchmark harness, the raw results, and the scripts that regenerate this table and figure are available at \url{https://github.com/pgcowbenchmarks/db-branching-benchmark}.

\begin{table*}[t]
  \centering
  \small
  \caption{Per-cycle provisioning time by strategy and data size (managed cloud), the data of Fig.~\ref{fig:provisioning} plus the shared-fixture rollback baseline. Medians in seconds of 2--12 runs (rollback: 10 cycles; fresh fixture and full restore: one timed cycle per size).}
  \label{tab:provisioning}
  \rowcolors{3}{gray!12}{white}
  \begin{tabular}{@{}llrrrrrrr@{}}
    \toprule
    \multicolumn{9}{@{}l}{\textit{Managed cloud: provisioning time (s)}} \\
    Provisioning strategy & Engine & 1\,GB & 2\,GB & 8\,GB & 32\,GB & 64\,GB & 128\,GB & 256\,GB \\
    \midrule
    In-memory fake & SQLite (client) & 27.5 & 28.9 & OOM\textsuperscript{a} & OOM & OOM & OOM & OOM \\
    Fresh fixture (drop/create/seed) & RDS PostgreSQL & 31.4 & 58.4 & 222.7 & 897.5 & 1{,}726 & 3{,}196 & 7{,}265 \\
    Shared fixture (transactional rollback)\textsuperscript{f} & RDS PostgreSQL & 0.34 & 0.39 & 0.39 & 0.40 & 0.59 & 0.61 & n.r.\textsuperscript{b} \\
    Full copy / restore & RDS PostgreSQL & 67.7 & 162.3 & 473.0 & fail\textsuperscript{c} & fail & skip & n.r. \\
    Copy-based branch (\texttt{TEMPLATE} copy) & RDS PostgreSQL & 8.53 & 17.2 & 70.5 & 320.3 & 632.9 & 1{,}104 & 2{,}275 \\
    Copy-on-write branch & Neon & 0.387 & 0.401 & 0.415 & 0.393 & 0.400 & 0.398 & 0.389 \\
    Copy-on-write clone & Aurora PostgreSQL & 454 & 369 & 353 & 452 & 362 & 461 & 401 \\
    \bottomrule
  \end{tabular}
  \par\smallskip
  \parbox{\linewidth}{\footnotesize
      \textsuperscript{a}Exhausted memory from 8\,GB.
      \textsuperscript{b}Not run at 256\,GB; n.r.\ = not run.
      \textsuperscript{c}Completed at 1, 2 and 8\,GB only (473\,s at 8\,GB); the 32 and
      64\,GB restores died mid-transfer over the client link (the 32\,GB attempt after 983\,s: a 786\,s dump plus 198\,s of restore), and 128\,GB was skipped because the dump would not fit on local disk.
      \textsuperscript{f}Cost baseline only, not an isolated per-cycle environment and not a usable construct for Branched-Database TDD:
      cycles share one database and reset by \texttt{ROLLBACK}, so committed work
      persists and cycles cannot run in parallel.}
\end{table*}

\subsection{Fidelity and quality: the defects a cycle can catch, and the cost of catching them late}
\label{sec:fidelity}

The fidelity claim is that a cycle run against a real, production-shaped branch can catch classes of defect that a mock or a synthetic seed cannot. This is an argument from mechanism supported by worked examples, and it needs no subject study: if a defect depends on a property of real data that a fixture does not reproduce, then no test against that fixture can surface it, whatever the sample size. Table~\ref{tab:defects} organizes the defect classes and states, for each, what catching it requires, because the relevant question is not only ``better than a mock'' (a low bar that any real database clears) but ``better than a real database seeded with synthetic data,'' which only production-shaped data clears.

\begin{table*}[t]
\caption{Data-dependent defect classes, why a fixture misses each, and the minimum a test environment needs to catch it. ``Production-shaped data'' is element (c); ``a real database'' is (b); ``governed data'' is the inherited governance property (Section~\ref{sec:provides}).}
\label{tab:defects}
\centering
\footnotesize
\rowcolors{2}{gray!12}{white}
\begin{tabular}{p{5.8cm} p{6.3cm} p{3.1cm}}
\toprule
Defect class & Why a fixture misses it & What catching it requires \\
\midrule
Referential integrity at real volume (join fan-out, cascades, orphans) & tidy 1:1 seeds hide many-to-many fan-out & production-shaped data \\
Distribution and skew (wrong results or plan blowups on hot keys) & uniform small seeds never trigger skew & production-shaped data \\
Null, sentinel, and missing-value handling & hand-built fixtures omit real nulls and legacy encodings & production-shaped data \\
Real-world dirtiness (encodings, time zones, format drift, duplicate keys) & clean seeds are clean by construction & production-shaped data \\
Migration against real data shapes (NOT NULL on real nulls, type narrowing, backfill at volume, unique index on real duplicates) & migrations apply cleanly to empty or seeded DBs but fail or corrupt on real data & production-shaped data \\
Access-control behavior (row-level security, column masking, per-user access) & ungoverned data never exercises the policy, so leaks pass silently & governed data \\
Engine and dialect semantics (triggers, constraints, computed columns) & in-memory fakes get dialect and stored logic subtly wrong & a real database \\
Concurrency and isolation anomalies on real state & appear only under realistic volume and access patterns & a real database \\
\bottomrule
\end{tabular}
\end{table*}

Three of these rows are important because they are defeated by neither a mock nor a real database with synthetic data: two isolate the value of production-shaped data, and the third, access control, the value of governance. We give a worked example of each; in every case the same test passes against the fake or the synthetic seed and fails against the branch.

\emph{Distribution and skew.} Consider a query that returns a page of the most active accounts. Against a uniform synthetic seed the database's query planner, the engine component that decides how to execute a query, uses an index and the result is correct and fast, so the test is green. Against a branch of real data, where a handful of accounts dominate and a long tail is nearly empty, the same query either returns a different ordering at the ties the seed never contained or drives the planner to a sequential scan that breaches the test's latency assertion. The defect is a property of the distribution, which the seed did not reproduce.

\emph{Migration against real data shapes.} Consider a migration that adds a NOT NULL constraint to a column, or a unique index across two columns. Against an empty or freshly seeded database the migration applies cleanly and the test is green. Against a branch of real data the migration fails, because real rows carry nulls in that column or duplicate pairs that violate the new index. This is exactly the evolutionary-database hazard that developer sandboxes were meant to catch~\cite{amblersadalage2006}, now caught in the inner loop, on production-shaped data, before the change is promoted.

\emph{Access-control behavior.} Consider an endpoint that must return only the rows a caller is permitted to see, enforced by row-level security or column masking. Against ungoverned synthetic data, or a mock, the policy is not in force and is never exercised, so a bug that returns forbidden rows passes silently. Against a governed branch the policy is active, and a test asserting that a restricted caller sees only permitted rows goes red the moment the code leaks data. Only a governed branch makes this behavior testable at all.

These examples ground a quality argument. The defect classes in Table~\ref{tab:defects} are precisely those a fake cannot surface, so today they escape the inner loop entirely and are found late, in integration, in staging, or in production, if they are found before a user meets them at all. The cost of a defect rises sharply with the delay in finding it: fixing a defect after delivery is on the order of a hundred times more expensive than fixing it during design, and avoidable rework consumes a large share of project effort~\cite{boehm2001}. Branched-Database TDD is therefore a shift-left philosophy aimed squarely at the data-dependent defects that are hardest and costliest to catch late, moving their detection to the earliest possible point, the moment the code is written. It also aligns the practice with the more durable half of the TDD evidence: across the empirical literature TDD's effect on external quality is consistently positive even where its effect on productivity is not~\cite{nagappan2008,rafique2013}, so extending TDD's reach to data-dependent behavior compounds precisely the benefit the evidence most supports.

\subsection{A controlled evaluation (pre-registered, future work)}
\label{sec:eval}

Whether Branched-Database TDD makes developers and agents measurably more effective, and how much it actually shifts defect detection earlier, are questions the existing literature cannot settle and that we do not settle here. It is the natural subject of a controlled experiment, and we specify one designed to meet the rigor-and-relevance concerns raised about the prior TDD evidence~\cite{munir2014}. The experiment would use industrially relevant, stateful tasks rather than the stateless katas of earlier studies, be pre-registered, and compare Branched-Database TDD against a mock-based inner loop and against an ephemeral-container inner loop. Three hypotheses follow the argument of this paper: that branching lowers per-cycle setup cost relative to the alternatives (attacking the productivity result of~\cite{rafique2013}); that it enables the smaller, more uniform cycles the dissection literature associates with TDD's benefit (operationalizing the granularity and uniformity measures of~\cite{fucci2017}); and that it both surfaces more of the data-dependent defects of Table~\ref{tab:defects} than synthetic fixtures do and moves their detection earlier, from integration or production into the inner loop, a shift-left effect with well-established cost implications~\cite{boehm2001}.

To make these hypotheses concrete, we adopt a pre-specified suite of metrics, each with a defined measurement, mapped to the dimension it bears on. For \emph{economics}: per-cycle provisioning time, measured as branch-creation time. For \emph{productivity}: developer blocked-wait time per sprint (retrospective survey), database-access requests per sprint (issue-tracker count), and team velocity (sprint metrics). For \emph{quality and shift-left}: migration-failure rate (deployment tracking) and the share of test coverage exercised against a real database rather than doubles (coverage report). We specify the metrics and the hypothesized direction of each effect, but assert no target magnitudes in advance; establishing them is the purpose of the experiment. This is also the experiment that would close the gap identified in Section~\ref{sec:agents}, whether a real, production-shaped branch beats mocks specifically for agent-written code, for which over-mocking by agents~\cite{hora2026} provides motivation but not yet an outcome measure. We note a threat to validity we cannot design away: the authors are associated with one implementation of the practice, and any such study must therefore use vendor-neutral baselines and invite independent replication.

\section{Discussion}
\label{sec:discussion}

\textbf{Implications for the evidence on TDD.} The empirical record on TDD is ambivalent about productivity and, on the most careful readings, confounded~\cite{rafique2013,karac2018}. Part of that ambivalence may be an artifact of how TDD has been studied. Because the controlled experiments use stateless tasks, they hold the cost of test data at zero and so cannot observe whether that cost is what erodes TDD's benefit on real systems. Branched-Database TDD turns the cost of realistic test data from a fixed condition into a variable that can be lowered, which makes it an instrument: a study that runs the same task with and without the stateful-fixture tax can isolate a factor the existing corpus held constant by design. Whatever such a study finds, the question can now be posed.

\textbf{Testing on real data in regulated settings.} The largest barrier to testing against real data has never been purely technical; it is governance. In regulated domains, production data is masked or off-limits, and teams fall back on simulating production in staging with synthetic data, validating changes late, before release~\cite{mammo2025}. That fallback is the very arrangement that lets the data-dependent defects of Table~\ref{tab:defects} survive until late. Branching changes the calculus in two ways. On a governed database, a branch carries the parent's access controls, row and column policies, and lineage, so a developer can test against real-shaped data without stepping outside the controls that made the data sensitive. Where even that is not permitted, deterministic, referential-integrity-preserving anonymization yields a branch that is production-shaped but de-identified. Either path moves a regulated team's real-data testing earlier, from a guarded staging environment into the development loop, without loosening the governance the regulation requires.

\textbf{The database as a control point for AI-assisted development.} As more code is written by agents, the artifact against which that code is checked becomes a control point. An agent optimizes toward a passing test, so what the test runs against determines what ``passing'' means. If the test runs against a mock, the agent can satisfy a fiction; if it runs against a real, production-shaped branch, passing requires the code to work against production-shaped data with its constraints in force. This reframes the value of real-data testing: not only that real data catches more (Section~\ref{sec:fidelity}), but that it narrows the space in which an agent can produce output that passes without being correct. The cheaper it is to put real data in front of the agent on every cycle, the more of its work is held to that standard.

\textbf{Limitations.} This paper introduces and argues for a practice; it does not measure its effect on developer or team outcomes, which we leave to the controlled evaluation of Section~\ref{sec:eval}. The economics result is structural and the fidelity result is an argument from mechanism; neither is a field study. The practice is scoped to the operational database of a transactional application, and its benefits are largest where data-dependent behavior and governance matter most; it should not be read as a claim about settings, such as pure computation, where those pressures are absent. Finally, governance on a branch, and the anonymization that substitutes for it in the strictest settings, is available on some databases and not others (Section~\ref{sec:cowdbs}); where it is absent, the practice runs on real-but-ungoverned data, still satisfying all four elements but forfeiting the access-control defect class (Table~\ref{tab:defects}) and much of the regulated-settings reach above.

\section{Conclusion}
\label{sec:conclusion}

Test-driven development has, for its whole history, kept the real database out of its fast loop, trading data fidelity for the speed the loop demands and treating that tradeoff as unavoidable. It was never unavoidable; it followed from what a realistic database cost to provision on every cycle. Copy-on-write branching removes that cost, and Branched-Database TDD is the practice that follows: running the entire red/green/refactor cycle, including the fast inner loop, against a real, production-shaped branch. The contribution is the combination of four elements that no prior practice unified, and in particular the fast inner loop on a real, production-shaped database. We have set out why the per-cycle economics favor branching and why the practice catches classes of defect a fake cannot, and we have specified the controlled evaluation that would test its effect on developers and agents directly. Branched-Database TDD is a practice, not a product, and it rests on a database capability that is now broadly available; we offer it for adoption and independent evaluation, and expect its value to grow as more code is written by agents held to what a real database will actually accept.


\begin{thebibliography}{00}
\bibitem{xata2026} Xata, ``Every AI agent needs a database it can break,'' xata.io, n.d.
\end{thebibliography}
\end{document}